\documentclass{iopjournal}
\usepackage{lmodern}
\usepackage{graphicx,capt-of}
\usepackage{ragged2e}

\usepackage{cite}
\usepackage{color}
\usepackage{amssymb,amsmath,amsfonts,bm}
\usepackage{pdflscape}
\usepackage{placeins}
\usepackage{subfigure}

\usepackage{caption}
\usepackage{orcidlink}
\usepackage{orcidlink}
\usepackage{subcaption}
\usepackage{romannum}
\usepackage{float}
\newcommand{\rom}[1]{\uppercase\expandafter{\romannumeral #1\relax}}

\def\beq{\begin{equation}}
\def\eeq{\end{equation}}
\def\ba{\begin{eqnarray}}
\def\ea{\end{eqnarray}}

\begin{document}


\title{  Ordering of two dimensional random-site Coulomb glass model at zero temperature}

 \author{Narendra Chhetri and Vikas Malik}
 
\affil{$^1$Department of Physics and Material Science, Jaypee Institute of Information Technology, Uttar Pradesh 201309, India}

\email{vikasm76@gmail.com}

\keywords{}
Coulomb glass, Monte Carlo simulation, Metropolis algorithm, cluster flipping, meta-stable states.

\begin{abstract}
In this paper, we study the possibility of phase transition for the two dimensional Coulomb glass random site model at zero temperature. The system was annealed to the minimum energy state using the Monte Carlo simulation. Further, the energy states were minimized using the cluster flipping. At disorder less than the critical disorder, the ground state has antiferromagnetic ordering. Finite size scaling was used to determine the value of the critical exponents. The critical exponent values were found to be $\nu= 1.000 \pm 0.0002,\tilde\gamma=1.93 \pm 0.066, \gamma = 2.23\pm 0.164 $, $\beta=0$, and the critical disorder value is 0.490. The discontinuity in the staggered magnetization around the critical region is consistent with the value of $\beta$. The order of phase transition from the charge ordered phase to disordered phase is not clear.

\end{abstract}

\section{Introduction}

Coulomb glass (CG) is used in systems where electrons are localized and interact through unscreened Coulomb interactions \cite{shklovskii2013electronic, pollak2013electron}. The Coulomb glass model has been used to describe the equilibrium and non-equilibrium properties of amorphous semiconductors, compensated semiconductors, granular metals\cite{beloborodov2007granular}, etc. The Hamiltonian of the CG model is given by \cite{PhysRevLett.49.758,baranovskii1979coulomb}
\begin{equation}
\label{CG hamiltonian}
    H= \sum_i\phi_i n_i+ \sum_{i,j} J_{ij} n_i n_j
   \end{equation}
where  $\phi_i$  is the  random  site  energy at the site $i$. $n_i$  is the occupation number that takes value $0$ (unoccupied site) and $1$ (occupied site). $J_{ij} = e^2/\kappa r_{ij}$ is the electron-electron interaction between the sites i,j separated by a distance $r_{ij}$ in a system having a dielectric constant $\kappa$. 
The study of the CG model depends on the types of disorder present in the system. On the basis of disorder present the CG can be studied using the two models, namely the lattice site model and the random site model (RSM). In the CG lattice model, the sites are located in the lattice and the disorder in the system is only due to the random site energies $\phi_i 's$ \cite{PhysRevB.95.184203}. In the random site model (RSM), the sites are placed randomly in the system \cite{PhysRevB.70.214203}. This leads to a disorder in the interaction energy $J_{ij}$. The disorder in on-site energies $\phi_i$ may be non-zero.  The analogous short-range model corresponding to the CG lattice model and random site model are the Random Field Ising Model (RFIM) and the Random Bond Ising Model(RBIM) respectively. The random field Ising model is a short range model with nearest neighbor interactions and random on site energies. In RBIM, there is no disorder in the on-site energies($\phi_i=0)$ and $J_{ij}'s$ are random. Both of these systems are reduced to the simple Ising model in the absence of disorder. 


          
Using the spin notation ($S_i = n_i - \frac{1}{2}$) in Equation\eqref{CG hamiltonian}, the CG Hamiltonian can be written as 
     
     \begin{equation}
     \label{CG spin notation}
     H= \sum _{i} \phi_i S_i + \sum_{i\neq j} J_{ij} S_i S_j
          \end{equation}
          where $S_i$ takes the value $1/2$ for an occupied site and $-1/2$ for an empty site (hole). Thus, in the absence of disorder, the Coulomb glass (CG) maps onto an antiferromagnetic Ising model with long-range interactions. At half-filling, the nearest-neighbor occupation alternates between occupied and empty sites, producing a checkerboard (charge-ordered) ground state. Therefore, the appropriate order parameter is the staggered magnetization. The staggered magnetization per site is defined as 
     \begin{equation}
     \label{Staggered magnetisation }
         m_s= \frac{1}{N} \sum_{i=1}^N  S_i(-1)^i
     \end{equation}
where N is the total number of sites in the system. In this study, we want to study the possibility of a phase transition for the two-dimensional(2D) RSM at $T=0$. We now discuss the phase diagram of the RFIM and lattice CG model. For the zero disorder case, the Ising model and CG model show a second order phase transition from the paramagnetic phase to an antiferromagnetic phase as the temperature decreases \cite{bhandari2020charge}. M$\Ddot{o}$bius and R$ \Ddot{o}$ssler \cite{PhysRevB.79.174206} showed  that the  critical exponents of the CG system with  zero disorder for  two and three dimensions were the same as those of the Ising system . This means that the long range CG system and the short range Ising system at zero disorder are in the same universality class\cite{PhysRevB.79.174206}. The domain coarsening study of the 2D CG model at zero disorder showed that the growth laws are analogous to the short range antiferromagnetic model for the symmetric (half filling) \cite{PhysRevE.99.052113,Sharma_2026} and asymmetric composition(slightly away from half filling) \cite{PhysRevE.109.014135}.  Goethe and Palassini \cite{goethe2009phase} investigated the critical properties and the phase diagram of three-dimensional(3D) CG in the lattice model. They found a  second order phase transition from the fluid phase to the charge ordered phase (COP) with critical exponents consistent with the RFIM universality class. 
 Phase ordering kinetic studies of the 2D CG lattice model \cite{PhysRevE.99.052113}at small disorders showed that the growth laws are similar to the short range 2D RFIM \cite{PhysRevE.85.021141}. 

 In the three-dimensional Coulomb glass (CG) model, the existence of a glass transition for disorder strengths  $ W > W_c$, where $W_c$ denotes the critical disorder, remains a subject of debate.  The population annealing study showed that there is a glass transition as the temperature is reduced \cite{PhysRevB.100.104418}. The equilibrium studies performed using the exchange Monte Carlo method did not show glass transitions as the temperature decreases \cite{PhysRevLett.102.067205,goethe2009phase}. 

For 2D RFIM, there is no finite temperature phase transition to a ferromagnetic ordered phase. The phase transition to the ferromagnetic phase occurs only at T=0 \cite{PhysRevE.59.R1295,aizenman1990rounding}. Hence, no phase diagram exists for the 2D RFIM at finite temperature. In contrast to 2D RFIM, a phase diagram exists for 2D CG model \cite{bhandari2019finite}. For W$<$ Wc at $T=0$ the ground state of the 2D CG lattice model has antiferromagnetic ordering. For disorders slightly above the critical disorder, the ground state consists of two large domains along with the other small domains \cite{preeti_jphyc}. At $T=0$,the system showed a first order phase transition \cite{PhysRevB.95.184203} from the charge ordered phase(COP) to the disordered phase as the disorder in the system increased. At finite temperatures and disorders less than the critical disorder, there was a second order phase transition from the fluid phase to the COP \cite{bhandari2019finite}, as the system was annealed from high to low temperature. The phase diagram for 2D RBIM \cite{PhysRevB.65.054425} is quite different from that of the 2D RFIM and 2D CG model. In RBIM, the concentration of antiferromagnetic bonds is $p$ and $1-p$ is the concentration of ferromagnetic bonds. At $T=0$ as the antiferromagnetic bond concentration increases, there is a transition from the ferromagnetic phase to the spin-glass phase at $p=p_c$ where $p_c$ is the critical concentration. For $p<p_c$, there is a transition from paramagnetic to ferromagnetic as the temperature of the system decreases. For $p>p_c$, the glass transition temperature is zero ib 2D and finite in 3D RBIM. Hence, spin glass transition can be seen in the 2D RBIM unlike the 2D RFIM and CG model. 

The presence of ferromagnetic ordering was confirmed for the 3D RFIM at finite\cite{PhysRevLett.59.1829,PhysRevLett.53.1747} and at zero temperature\cite{PhysRevB.64.214419,PhysRevLett.57.1251}. The order of the phase transition in the 3D RFIM is controversial for T=0. For T=0, the value of the critical exponent $\beta$ suggested that there was a discontinuity in the magnetization, so the transition should be of the first order. But the non-appearance of the multi-peaks structure (implying phase coexistence) and the absence of latent heat suggested the second order(continuous) phase  transition\cite{rieger1995critical, PhysRevB.48.3177}.

 In the 3D random site CG model \cite{PhysRevB.70.214203} with zero onsite disorder energies ($\phi_i=0$), antiferromagnetic ordering has been observed at low temperatures and disorder strength. The disorder was introduced in the system by allowing the site to move a maximum distance $r$ from their lattice positions randomly. As the value of $r$ increased, the disorder in the interaction energies $J_{ij}$ also increased. 
     
 At high disorders, CG shows a glassy phase due to the competition between the long range Coulomb interaction and disorder.  Experimental and numerical studies on the CG system have shown non-equilibrium effects such as aging \cite{PhysRevLett.84.3402,PhysRevLett.99.046405}, memory\cite{lebanon2005memory,article,articles}, and slow relaxation \cite{PhysRevLett.103.126403,RUIZ1994445}.
The effect of annealing (leading to decrease in disorder in the system) on slow relaxation  has been studied experimentally \cite{PhysRevB.95.214207}, and numerically \cite{PhysRevB.108.094208,dgph-njm1}. A study of relaxation dynamics in the two-dimensional random-site Coulomb glass (CG) model using linearized rate equations demonstrated that reduction in the onsite disorder is not the primary cause of the faster relaxation observed upon annealing the system \cite{dgph-njm1}. Instead, the increase in the localization length associated with decreasing disorder was identified as the more significant factor responsible for the faster relaxation. Another aspect of annealing may be the decrease in positional disorder in the sample sites. So, the establishment of a phase diagram for the 2D RSM becomes important to study the relaxation effects at disorders greater than the critical disorder. 

In this paper, the random onsite energies are set to zero ($\phi_i = 0$), and the system is studied at half filling. The disorder arises from fluctuations in the unscreened Coulomb interaction energies due to the random spatial distribution of the sites. In this work, we investigate the zero-temperature $(T=0)$ behavior of the model and examine the possibility of a phase transition as the positional disorder of the sites increases. The paper is organized as follows. In section 2, we look at the simulation details. The results are shown in section 3 . In section 4, we discuss our results and give  conclusions.

 \section{ Simulation}
We first describe how  disorder is introduced into the model. Initially, each site was placed in a lattice position in a square lattice of size $L^2$. Each site is displaced from its lattice position by a maximum distance of $r$ which denotes the strength of disorder in the system. The displacement distance (d) of a site from its lattice position is chosen randomly from the probability distribution. 
     \begin{equation}
        P(d)= \begin{cases}
            \dfrac{1}{r}, &  0< d \leq r\\
             
              0, & d>r
        \end{cases}
        \end{equation}
The angle of displacement is chosen uniformly from 0 to $2\pi$. This implies that a site can be displaced to any position inside of a circle of radius r centered around the lattice point. So, initially the distance between the two nearest-neighbor lattice sites is the lattice spacing '$a$'. After displacement from the lattice position, the distance at which the two nearest neighbor sites may be greater than or less than '$a$'. So, the interaction energy for the nearest neighbor sites for a zero disorder system is $V_0 \sim 1/a$ and after the introduction of positional disorder it becomes $V_0\pm\Delta V$ where $\Delta V$ is the change in the interaction energy. The minimum distance between any two sites was kept as $0.05 a$.

 To determine the ground state, we used Monte Carlo (MC) simulation \cite{landau2021guide,newman1999monte} and annealed the system. The system was initially prepared in a high temperature state. This was done by randomly assigning $S_i=+1/2$ to half of the sites and $S_i=-1/2$ to the rest. This assignment means that we are working on a half filling case. In half filling, the number of electrons is equal to  half of the total number of sites. Since the total number of electrons is conserved, one uses Kawasaki dynamics to simulate the system. An electron can only jump to an empty site (hole), which implies that the two spins with opposite signs change signs when an electron-hole transition takes place. We now describe the MC procedure used. At each MC step, an electron and a hole were randomly chosen. This means that two spins with opposite signs were chosen for exchange. The energy needed for the exchange of an electron at site i with a hole at site j is given by
      \begin{equation}
 \Delta E= \epsilon_j - \epsilon_i - \frac{1}{r_{ij}} 
      \end{equation} 
      where $\epsilon_j$, $\epsilon_i$ are the Hartree energies of the hole and electron at the site j, i respectively. The Hartree energy of a particle at site k is defined as 
      \begin{equation}
          \epsilon_k = \sum_{l\neq k} J_{kl} S_l
               \end{equation}
          The transition is allowed using the probability distribution (P),
         \begin{equation}
             P = \begin{cases}
                 1, & \Delta E\leq0 \\
                 \exp{\dfrac{-\Delta E}{T}}, & \Delta E> 0
             \end{cases}
         \end{equation}
This transition rule is the Metropolis algorithm \cite{metropolis1953equation}. Once a successful transition is made, the Hartree energy at each site is updated. This whole procedure is a single  MC step and $n_r$ MC sweeps were performed at each temperature to equilibrate the system. Each MC sweep consisted of $N$ MC steps  where $N=L^2$ is the total number of sites in the system. The system temperature was decreased in small steps and the MC simulation was performed for times greater than the equilibration time for each temperature. The minimum energy state achieved during the MC simulation was identified.

\begin{figure}[H]
              \centering
               \includegraphics[width=7 cm]{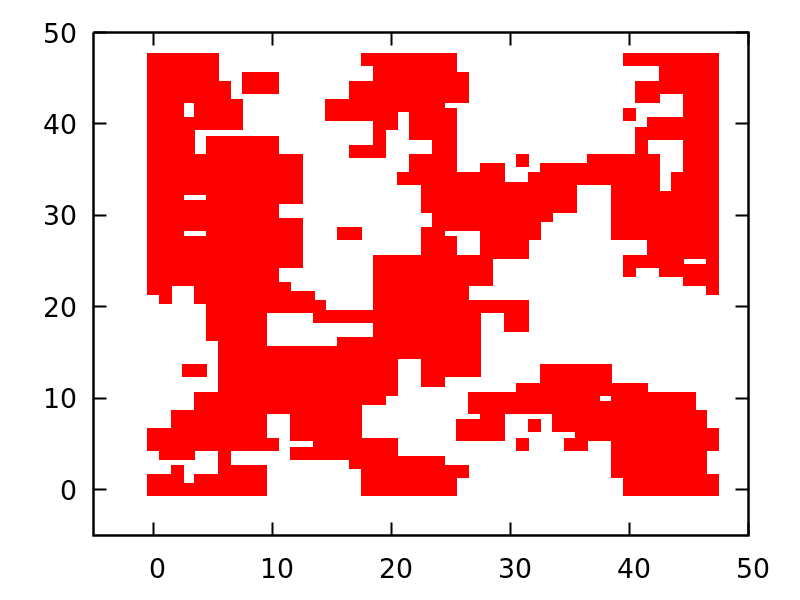}
              \includegraphics[width=7 cm]{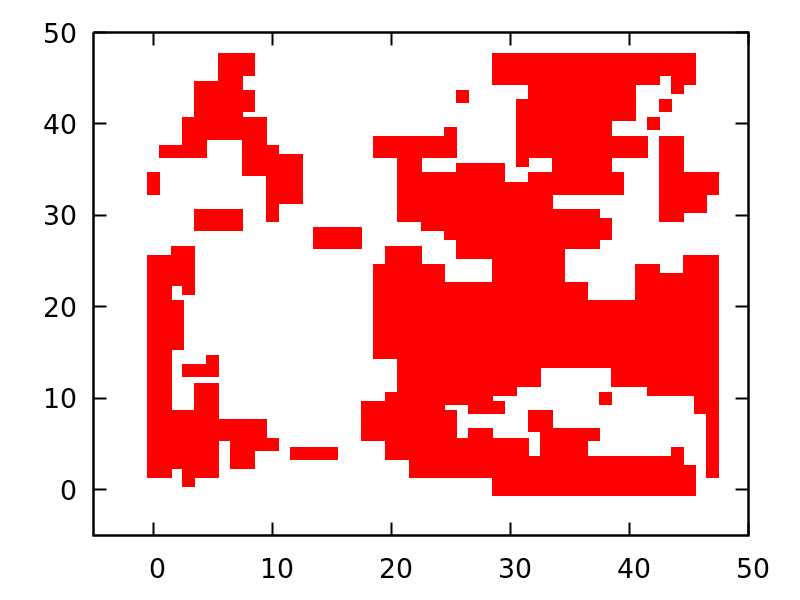}
              \includegraphics[width=7 cm]{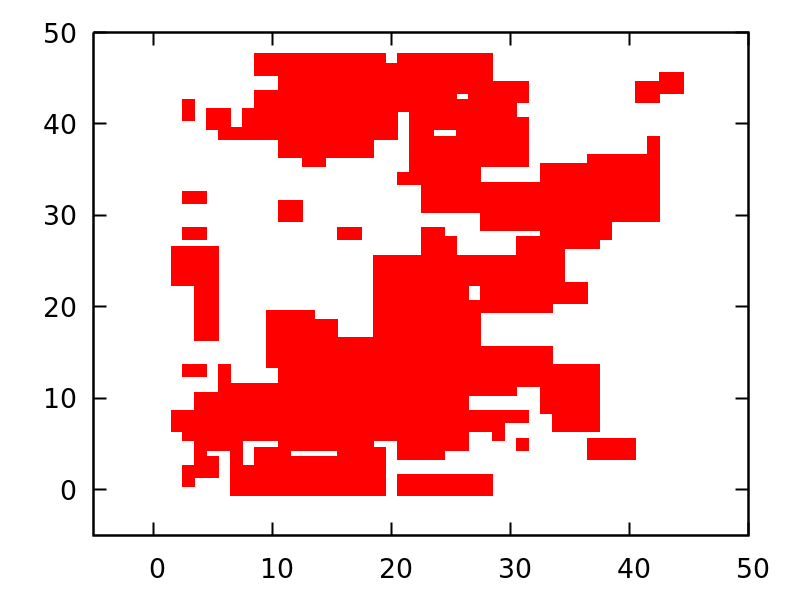}
              \includegraphics[width=7 cm]{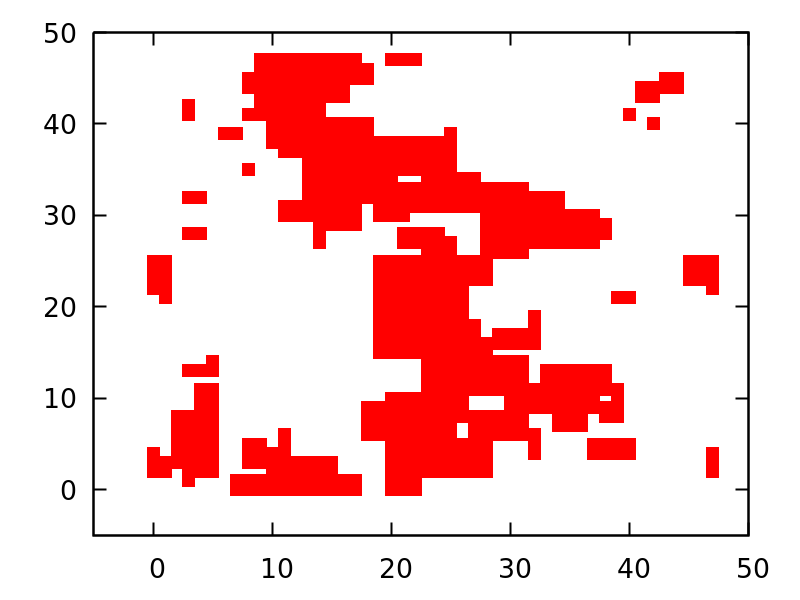}
              \caption{Domain picture of four different metastable states for disorder r = 0.53 for system size L=48.}
              \label{domain picture}
          \end{figure}

\begin{figure}
              \centering
              \includegraphics[width=1\linewidth]{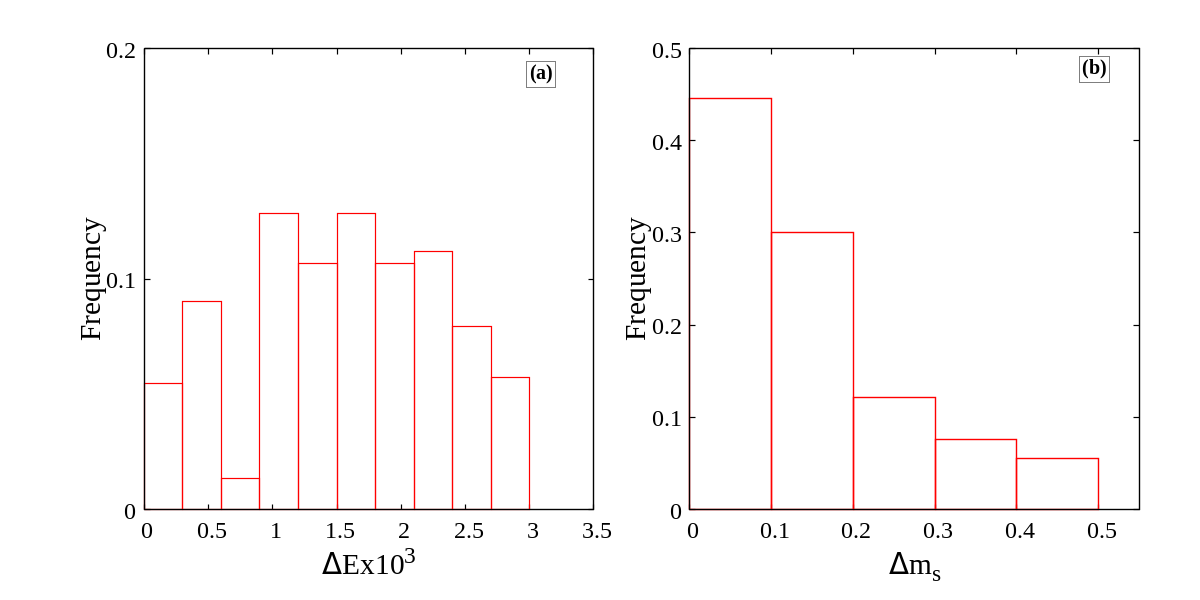}
             \caption{(a) shows the frequency of relative change in energy (b) shows the frequency of change in the staggered magnetization after the use of cluster flipping algorithm for $L$=48, $r$=0.48. }
              \label{clustereffect}
              \end{figure}

 In the 2D CG lattice  model, for a particular disorder configuration, minimum energy (metastable) states were identified by running the MC simulation using different initial states. The minimum energy states had domains that were pinned at  certain locations. Domains (clusters) were identified using the Hoshen-Kopelman algorithm \cite{hk}. A domain (cluster) is defined as a group of nearest neighbor spins with antiferromagnetic ordering. The difference in metastable states in terms of energy and $m_s$ was very small for the lattice CG model. To test this picture, we found the minimum energy configurations for a particular disorder configuration by choosing different initial spin configurations. We found that the minimum energy states obtained differ substantially in terms of the position of the domains from each other. This is shown in figure \ref{domain picture} for $r$ = 0.53, for four different initial spin configurations. Thus, the system has many metastable states with different values of $m_s$. To determine the ground state more accurately, we found the minimum energy states for ten different initial spin configurations for each disorder configuration. The state having the minimum energy  of the ten minimum energy configurations was chosen as the ground state. We then compared the energy of the ground state with that of the antiferromagnetic state. To create the antiferromagnetic state, we assign S(l,m)= $(-1)^{l+m}$ $\times 0.5$ to the site associated with the lattice state (l,m). Note that by flipping all spins, the energy of the system does not change. We found that for many disorder configurations, the energy of the minimum energy state was greater than the energy of the corresponding antiferromagnetic state . Doubling the simulation times did not change the results significantly. This implies that the clusters formed after the Monte Carlo simulation are stable. Thus, for the minimum energy states having more than one domain (cluster), we then further used cluster flipping algorithm \cite{PhysRevB.95.184203} to reduce the energy of the minimum energy state achieved by MC simulation. The result of a cluster flipping algorithm at $r$= 0.48 for the relative change in energy $\Delta E $ and the change in staggered magnetization $
 \Delta m_s$  is shown in figure \ref{clustereffect}. Here, $\Delta E = [E^{(b)}-E^{(a)}] /E^{(b)} $ where $E^{(b)}$ ($E^{(a)}$) is the energy of the system before (after) the flipping of the clusters. Similarly, $\Delta m_s = ||m_s^{(b)}|-|m_s^{(a)}||$ where $m_s^{(b)}$($m_s^{(a)})$ is the staggered magnetization before (after) the flipping of the clusters. Figure \ref{clustereffect} shows that although cluster flipping results in only a small change in system energy, it produces a substantial change in staggered magnetization ($m_s$).
 
\section{ Results}
        
\subsection{ \textbf{Staggered magnetization}}

\begin{figure}[H]
             \centering
\includegraphics[width=0.7\linewidth]{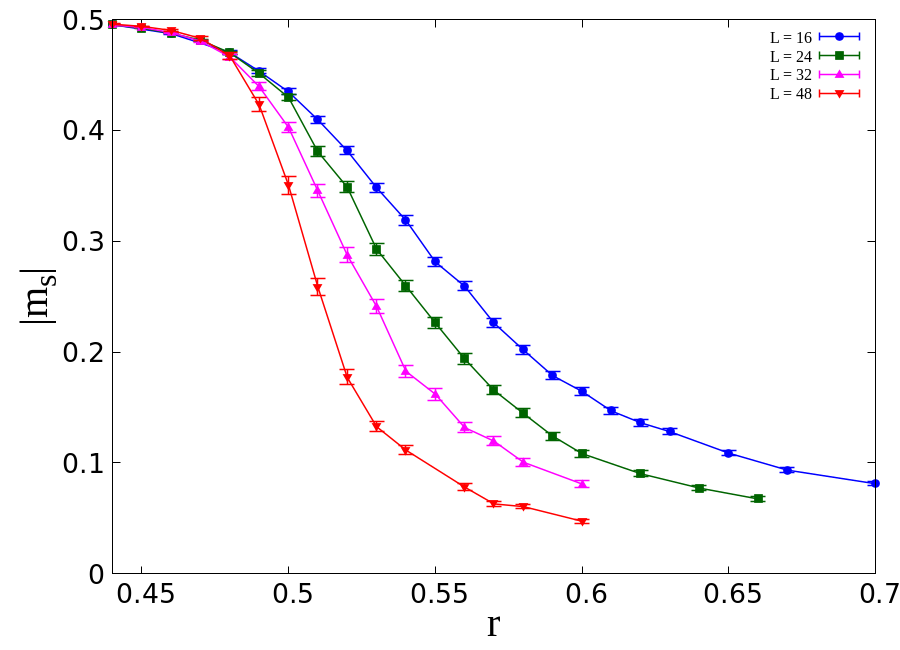}
    \caption{Behavior of staggered magnetization $|m_s|$ as a function of disorder $r$ for different system sizes.}
      \label{stagered plot}
  \end{figure}

 In the three-dimensional random-site Coulomb glass (CG) model, the ground state exhibits antiferromagnetic ordering at low disorders \cite{PhysRevB.70.214203}. We therefore use staggered magnetization to investigate the presence of a phase transition at $T=0$ as the disorder in the system decreases.  We have taken four system sizes L= 16, 24, 32, 48. The number of configurations taken for the system sizes 16, 24, 32, 48 is 1000, 600, 400, and 400, respectively.  We now investigate the presence of antiferromagnetic ordering at $T=0$ for the 2D RSM CG model as the disorder in the system decreases. Figure \ref{stagered plot} shows the variation of the absolute value of the staggered magnetization {$|m_s|$} with the disorder $(r)$. For large disorder, ($|m_s|$) remains close to zero, indicating the absence of long-range antiferromagnetic order. We observe that the values of {$|m_s|$} increase from zero value as the value of $r$  decreases and saturates to a finite value ($0.5$) as the disorder further decreases. The transition to an antiferromagnetic state becomes sharper as the system size increases, indicating a disorder driven phase transition in the thermodynamic limit. In addition, the transition to the antiferromagnetic state occurs at smaller values of $r$ as $L$ increases.\par

    \subsection{\textbf{Susceptibility}}
\begin{figure}[H]
 \centering
 \includegraphics[width=0.7\linewidth]{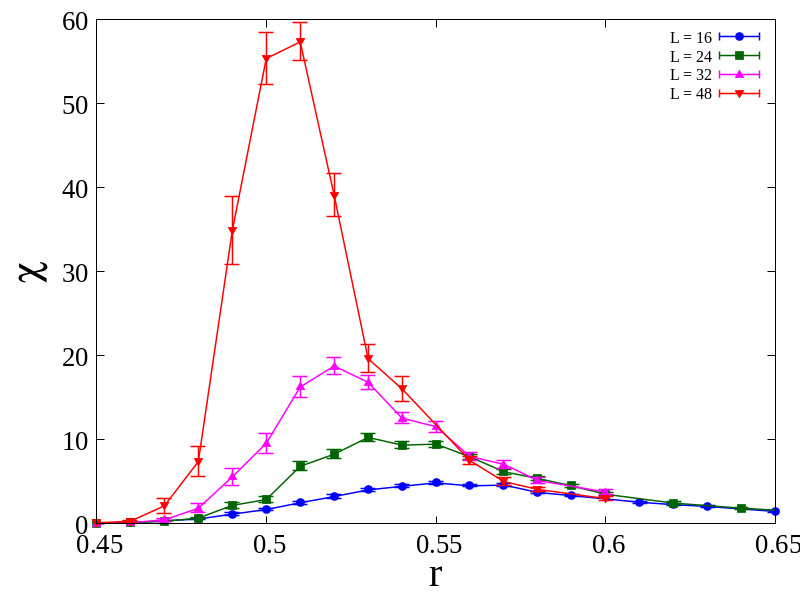}
 \caption{Behavior of susceptibility $\chi$ as a function of maximum displacement $r$. }
   \label{xivsrplot}
    \end{figure}

\begin{figure} [H]
        \centering
        \includegraphics[width=0.7\linewidth]{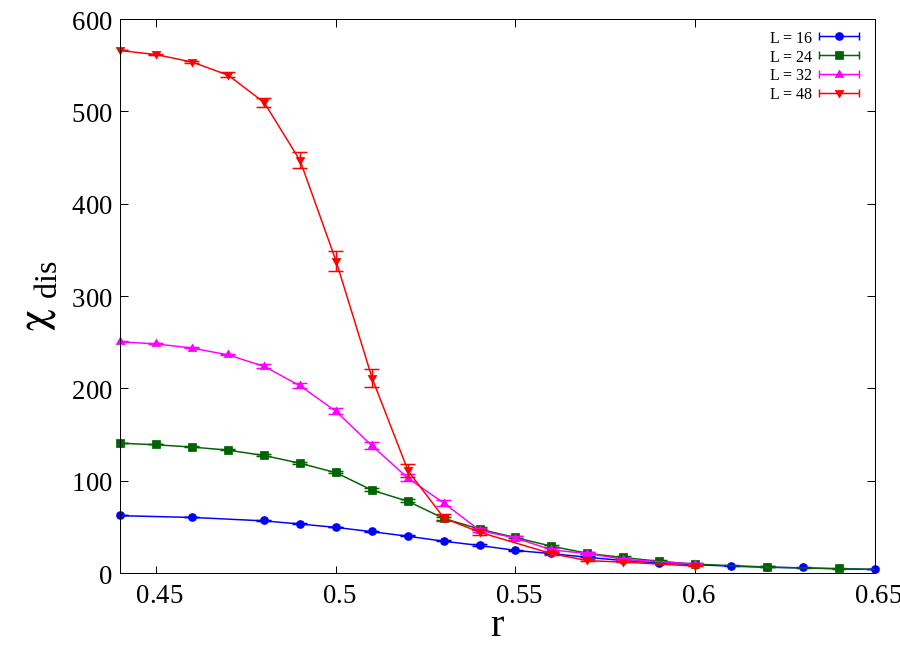}
        \caption{Behavior of susceptibility $\chi_{dis}$ as a function of maximum displacement $r$.}
        \label{xidisvsr}
    \end{figure}

   To further investigate antiferromagnetic ordering, we calculate antiferromagnetic susceptibility ($\chi$), which is defined as

    \begin{equation}
              \chi = N(<m_s^2> - <m_s>^2)
    \end{equation}
     where $<>$ denotes the averaging over different disorder configurations. As shown in figure \ref{xivsrplot}, the peak of $\chi $ shifts towards the left (smaller values of $r$ ) as the size of the system increases. We also calculate the disconnected susceptibility, which is defined as
        \begin{equation}
              \chi_{dis}= N<m_s>^2
        \end{equation}
         The plot between disconnected susceptibility and disorder $r$ is shown in figure \ref{xidisvsr}. As can be seen, the value of disconnected susceptibility decreases from its saturation value to zero as the disorder in the system increases, irrespective of the system's size. We now use finite size scaling analysis to find the different critical exponents and the critical radius.   
          
\begin{figure}[H]
\centering
\includegraphics[width=0.7\linewidth]{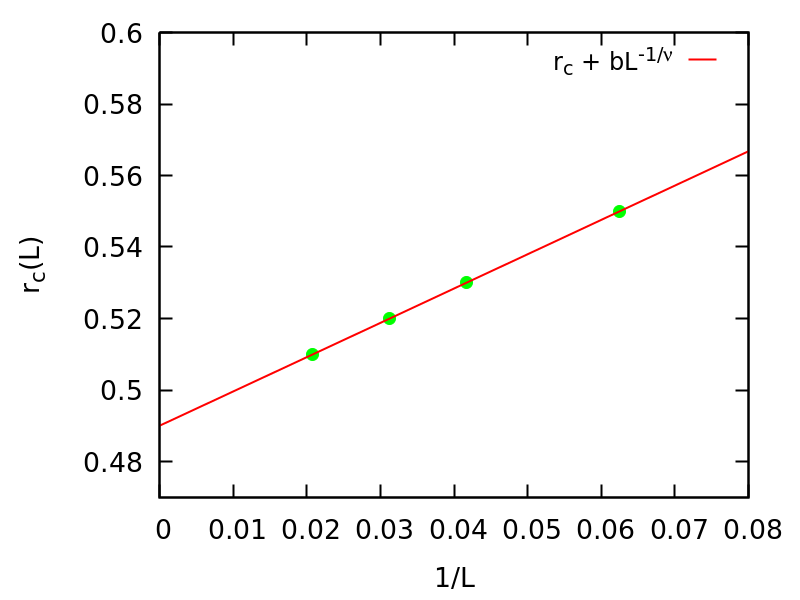}
  \caption{Plot of $r_c(L)$ versus $L^{-1/\nu}$. The intercept on the y-axis gives the value of critical radius $r_c^*$.}
     \label{rc*plot}
 \end{figure}

\subsection{\textbf{Critical radius}}
The critical radius $r_c(L)$ is the value of $r$ at which the peak in $\chi$ occurs for a system of size L. The variation of critical radius $r_c(L)$ with system size (L) is shown in figure \ref{rc*plot}. The critical radius $r_C^*(L \to \infty)$ is estimated using the relation 
        \begin{equation}
        \label{critical radius}
            r_c(L)=r_c^* + bL^{-1/\nu}
                 \end{equation}
where $r_c^*$, $b$, $\nu$ are the fitting parameters. Fitting $r_c(L)$ versus $L^{-1}$ using \eqref{critical radius} gives the value of the critical radius $r_c^*$ and the critical exponent of correlation length $\nu$ as $r_C^*= 0.490$ and $\nu = 1.000 \pm 0.0002$. For a first order transition  $\nu$ should have value $2/D$ where $D$ is the dimension \cite{PhysRevB.95.184203}. As can be seen, the correlation-length exponent ($\nu$) satisfies this relation, suggesting that the two-dimensional random-site Coulomb glass model may undergo a first-order phase transition to an antiferromagnetically ordered state as the disorder decreases. Similar results were found for the 2D CG lattice model \cite{PhysRevB.95.184203} and a similar value of $\nu$ was found for the study of the ferromagnet-to-paramagnet transition of the four-dimensional RFIM  with Gaussian distribution of random fields \cite{hartmann2002critical}.

\subsection{\textbf{Critical Exponents}}
For the thermodynamic phase transition of a quantity $A(t,L)$ that behaves like A$_\infty \sim  t^{-x}$ in the infinite system, the finite size scaling function is \cite{rieger1995critical}. 
          \begin{equation}
          \label{FSS}
              A(t,L) = L^\frac{x}{\nu} \Tilde {A} (tL^\frac{1}{\nu})
          \end{equation}
  where $t=T-T_c$, where $T$ is the temperature of the system and $T_c$ is the critical temperature.
Similarly to equation \eqref{FSS}, for the case T=0, as r is varied, the finite size scaling relationships for $m_s $ and $\chi_{dis}$ are 
       \begin{equation}
       \label{msFss}
         m_s(r,L)= L^{\frac{-\beta}{\nu}} \Tilde {M}{((r-r_c)L^\frac{1}{\nu})}
       \end{equation}
\begin{equation}
\label{chidisFss}
         \chi _{dis} (r,L)= L^\frac{\tilde\gamma}{\nu}\tilde\chi_{dis} ((r-r_c)L^\frac{1}{\nu})   
    \end{equation}
where $r_c$ is the critical radius determined by using \eqref{critical radius}. 

\begin{figure}[H]
       \centering
       \includegraphics[width=0.7\linewidth]{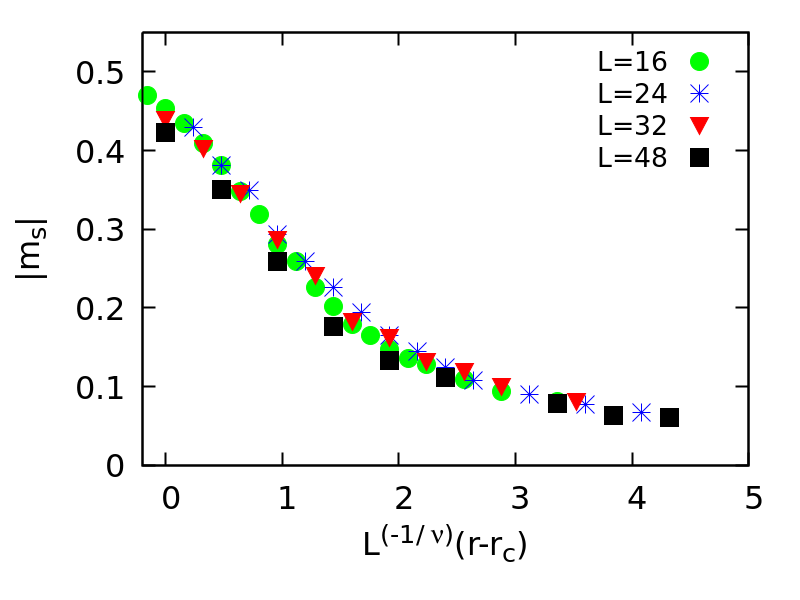}
       \caption{The scaled plot of absolute value of staggered magnetization $ |m_s|$ }using the parameter $\nu $ and $r_c$.  
       \label{msscaling}
   \end{figure}

We first determine the critical exponent $\beta$. The magnetization data shown in figure \ref{stagered plot} collapse onto a single scaling curve after omitting the factor $L^\frac{-\beta}{\nu}$ and using $r_c=0.490$ and $\nu=1.0$ as shown in figure \ref{msscaling}. This scaling behavior suggests that the order-parameter exponent $\beta$ is either zero or negligibly small.  Similar results for exponent $\beta$ were found in the study of 3D RFIM at $T \neq 0$ \cite{rieger1995critical} and at $T= 0$ \cite{middleton2002three,PhysRevB.67.014413,hartmann1999universality}. Similar value of $\beta$ was reported for the 2D lattice CG model studied at $T=0$\cite{PhysRevB.95.184203}.
    
\begin{figure} [H]
              \centering 
              \includegraphics[width=0.7\linewidth]{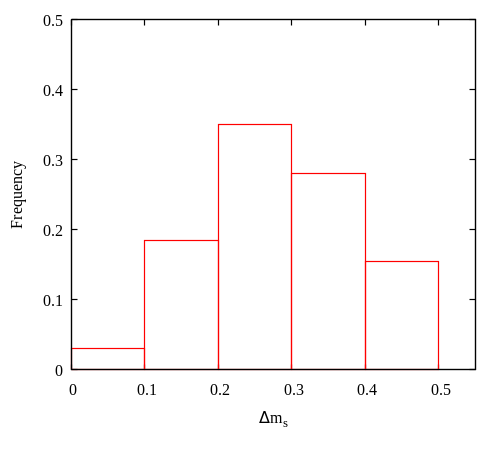}
              \caption{Frequency of the jump in the $m_s$ as the disorder in the system is decreased for L= 48.}
              \label{msjump}
          \end{figure}

The value of $\beta=0$ suggests a discontinuous jump in the staggered magnetization, indicating the possibility of a first-order phase transition. We show in figure \ref{msjump} the frequency of the jump in the staggered magnetization around the critical radius as the disorder in the system decreases for L= 48. Here $\Delta m_s$ denotes the absolute change in $m_s$. One observes that the frequency of large jumps in $m_s$$(\Delta m_s)$ is very large, which supports the picture of discontinuity in $m_s$.
    
We now perform a finite-size scaling analysis of disconnected susceptibility to further characterize the critical behavior of the system. At $r=r_C$, equation \ref{chidisFss} can be written as 
\begin{equation}
    \chi_{dis}^c(L) \sim L^\frac{\tilde\gamma}{\nu}    
\end{equation}
where, $\tilde \chi_{dis}^c =    \chi_{dis}(r=r_c,L)$.

\begin{figure}[H]
    \centering
    \includegraphics[width=0.7\linewidth]{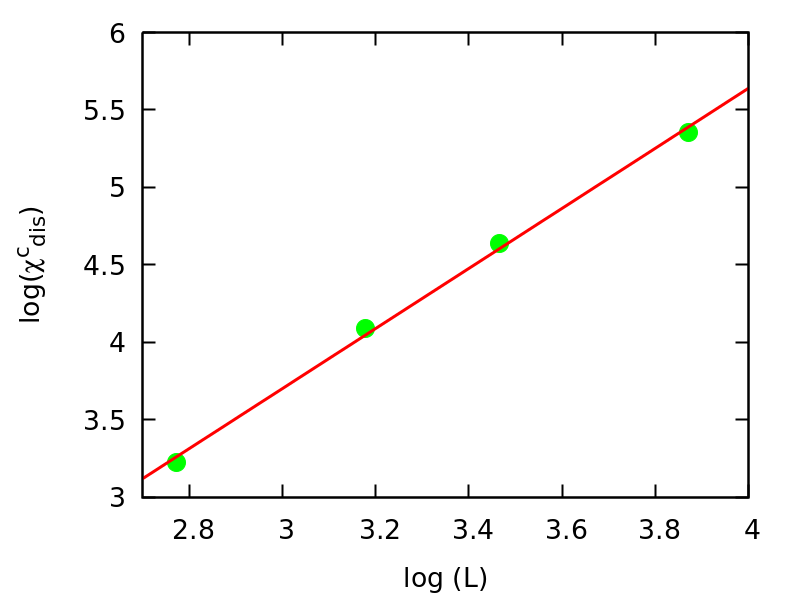}
    \caption{Shows the plot between $log(\chi_{dis}^c)$ and $log(L)$. The slope of the line gives the critical exponents $\tilde\gamma/\nu$}
    \label{logxidisvslogl}
\end{figure}

\begin{figure}[H]
    \centering
    \includegraphics[width=0.7\linewidth]{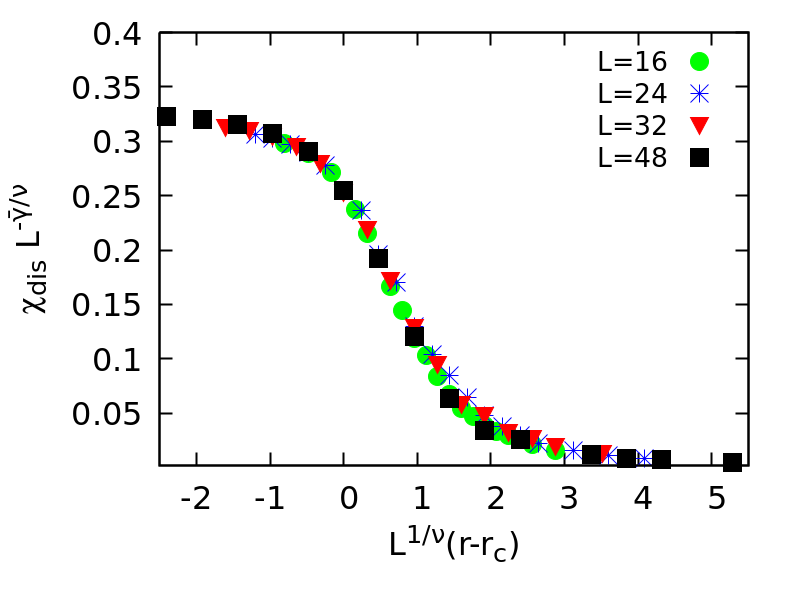}
    \caption{Shows the scaled plot of the disconnected susceptibility with the parameters $r_c$, $\frac{1}{\nu}$, and $\frac{\tilde \gamma}{\nu}$.}
    \label{xidisccaling}
\end{figure}

 We use a log-log plot between $L^\frac{\tilde\gamma}{\nu}$ and $\chi_{dis}$ to  extract the exponent $\frac{\tilde\gamma}{\nu}$ as shown in figure \ref{logxidisvslogl} .
The value of the critical exponent found from the slope of the log-log plot between $\chi_{dis}^c$ and $L$ is, 
\begin{equation}
\label{gammabar}
    \centering \frac{\tilde\gamma}{\nu}=  1.93 \pm 0.066
\end{equation}
The value of $\frac{\tilde\gamma}{\nu}$ was found to be consistent with that of the 3D lattice site model at zero disorder \cite{bhandari2020charge}.  Using the value of $\frac{\tilde\gamma}{\nu}$ we tried to scale the plot of $\chi_{dis}$(figure \ref{xidisvsr}) for all L. A good scaling was obtained as shown in  figure \ref{xidisccaling}.

 Next, we calculate $\chi_{max}(\chi$ at $r=r_c$) for each L. Using the slope of the log-log plot of $\chi_{max}$ vs L, the value of $\frac{\gamma}{\nu}$ is found to be\par
\begin{equation}
\label{gamma}
   \centering \frac{{\gamma}}{\nu}= 2.23\pm 0.164
\end{equation}
Putting the value of $\nu=1$ in equation \eqref{gammabar} and \eqref{gamma}, the value of the critical exponents is
$\nu= 1.000 \pm 0.0002,  \hspace{20mm}  \beta=0,  \hspace{20mm} \tilde\gamma=1.93\pm 0.066 , \hspace{20mm} \gamma = 2.23 \pm 0.164 $.

\subsection{\textbf{Distribution of staggered magnetization}}
\begin{figure} 
        \centering
        \includegraphics[width=0.7 \linewidth]{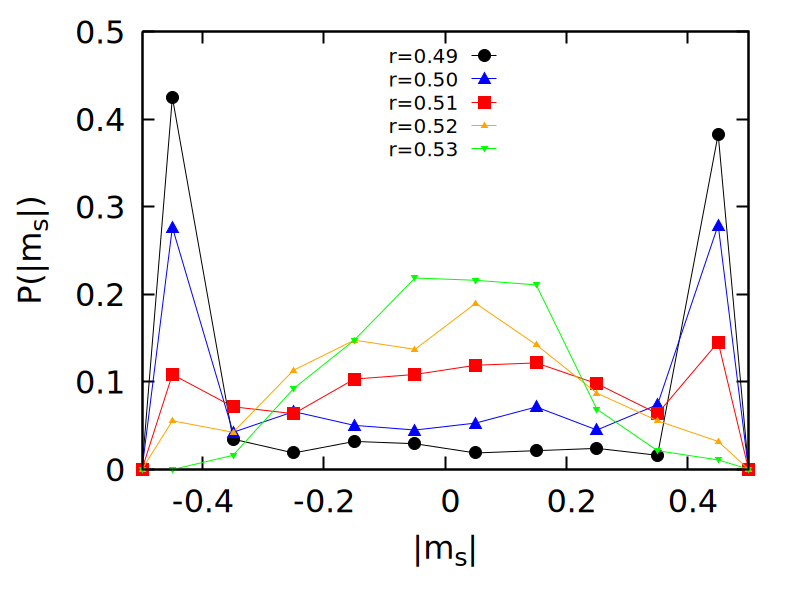}
        \caption{Distribution of the absolute value of staggered magnetization for L=48. The critical radius $r_c(L=48) = 0.51$.}
        \label{three peak}
    \end{figure}

   To further determine the order of the phase transition, we look at the probability distribution of staggered magnetization P$(m_s)$ with disorder. In the first order phase transition one normally observes the three peak structure when $P(m_s)$ is plotted from $-m_s$ to $+m_s$ \cite{PhysRevB.95.184203} with sharp peaks centered around $m_s=0.5,-0.5,$ and $0.0$. The figure presented \ref{three peak} is for the largest system size, L=48. One can see from \ref{three peak}, for $r <r_c$ , there are two peaks centered around $0.5$ and $-0.5$ indicating antiferromagnetic ordering in the ground state. For $r >r_c$, there is a broad peak centered around $m_s=0.0$ indicating that the ground state does not have antiferromagnetic ordering. At $r=r_c$, no three peak structure is obtained. Similar results were obtained for smaller system sizes, suggesting that phase coexistence is absent over the range of system sizes studied. This observation implies that either the transition is not first-order or the system sizes considered are too small to reveal phase coexistence. A similar case is observed in 3D RFIM. Here, too, discontinuity in the staggered magnetization was observed but multi-peak structure was not found\cite{RUIZ1994445}.
     
 \section{Conclusions}
    In this paper a two dimensional Coulomb glass model at half filling  with random site disorder at zero temperature is studied. To introduce disorder in the system each lattice site was allowed to move in an arbitrary position inside a circle centered around the lattice site and of radius $r$. The radius $r$ denotes the degree of disorder in the system.  To determine the ground state, we  used a Monte Carlo simulation to anneal the system from a high temperature state to a very low temperature state. The energy of the system was further minimized by using the cluster flipping algorithm. Finite-size scaling was used to determine the critical exponents using four system sizes L= 16, 24, 32, and 48. The critical radius for each L was determined by locating the maximum value of $\chi$ at all the L values. Using finite size scaling analyzes, the critical radius ($r_c$) was found to be 0.49. The value of the critical exponents were found to be $\nu=1.000 \pm 0.0002$, $\beta=0$, $\Tilde{\gamma}= 1.93\pm 0.066 $, $\gamma=2.23 \pm 0.164 $. The value of the critical exponents found characterized that the transition around the critical point was the first order transition. We also found that there are large jumps in $m_s$  around $r_c$ indicating discontinuity in $m_s$ which is a feature of the first order phase transition. But, the non-appearance of the three-peak structure did not allow us to conclude the first order transition from the COP to the disordered phase in the 2D RSM. Hence, the order of the phase transition to the antiferromagnetic ground state is still not clear  for the 2D RSM.
     
    The phase transition in the 2D RSM Coulomb-glass model can be further investigated by incorporating weak disorder in the onsite energies.

\ack{V.M. acknowledges funding from the Science and Engineering Research Board, India, under Research Grant No. CRG/2022/004029. We wish to thank the high-performance computing facility 'Ramanujam Universe' at JIIT Noida for the computational facility. }


\roles{V.M. conceptualized the problem. N.C performed numerical simulation work. V.M. and N.C interpreted the results. Both authors contributed equally to the writing of the paper.}

\data{ Data will be made accessible upon reasonable request.}

\bibliographystyle{ieeetr}
\bibliography{mybib}

 \end{document}